\documentclass{article} 
\usepackage{iclr2027_conference,times}

\usepackage{amsmath,amsfonts,bm}

\def\eqref#1{equation~\ref{#1}}

\def\1{\bm{1}}

\DeclareMathAlphabet{\mathsfit}{\encodingdefault}{\sfdefault}{m}{sl}
\SetMathAlphabet{\mathsfit}{bold}{\encodingdefault}{\sfdefault}{bx}{n}

\usepackage{hyperref}
\usepackage{url}
\usepackage{float}
\usepackage{algorithm}
\usepackage{algpseudocode}
\usepackage{graphicx}
\usepackage{enumitem}
\usepackage{booktabs}
\usepackage{titlesec}
\usepackage{amssymb}
\setlist[itemize]{
  leftmargin=*,
  topsep=2pt,      
  itemsep=1pt,     
  parsep=0pt,      
  partopsep=0pt
}

\titlespacing*{\section}{0pt}{6pt plus 2pt minus 2pt}{3pt plus 1pt minus 1pt}
\titlespacing*{\subsection}{0pt}{4pt plus 1pt minus 1pt}{2pt plus 1pt minus 1pt}

\title{Creating Music as a Go Player: a Process Reward Model of Music Generation}

\author{
\begin{tabular}{@{}l@{}}
\textbf{Ziya Zhou$^{1}$,
Hongrui Wang$^{1}$,
Haotian Zhou$^{2}$,
Jiahao Pan$^{1}$,
Bei Liu$^{1}$,} \\
\textbf{Zecheng Li$^{2}$,
Jing Li$^{3}$,
Jiaxin Yang$^{2}$,
Wei Xue$^{1,*}$,
Yike Guo$^{1,*}$}
\end{tabular}
\\[6pt]
$^{1}$The Hong Kong University of Science and Technology, Hong Kong, China \\
$^{2}$Central Conservatory of Music, Beijing, China \\
$^{3}$Independent Researcher, China \\
[4pt]
\texttt{zzhoucp@connect.ust.hk} \\
\texttt{\{weixue,yikeguo\}@ust.hk} \\
$^{*}$Corresponding authors
}

\iclrfinalcopy 
\begin{document}

\maketitle

\begin{abstract}
 Evaluating and aligning music generation systems remains challenged by the gap between static, outcome-level labels and the intrinsically dynamic, process-dependent nature of musical quality. Existing post-training methods rely primarily on coarse global rewards, restricting fine-grained policy optimization and leaving models incapable of localized error correction. Inspired by value function temporal difference (TD) learning in computer Go (e.g., AlphaGo)—where dense intermediate values are derived from sparse outcomes—we introduce MusicGo, a process reward model that assigns dense temporal rewards to partial musical sequences. By framing process reward estimation as predicting the likelihood that a prefix leads to a high-quality completion within a TD framework, MusicGo converts sparse track-level preferences into fine-grained process supervision with minimal human process annotations. Correspondingly, we release MusPR, the first dataset for training and validating process reward models in music generation. Furthermore, we evaluate MusicGo in offline and online reinforcement learning settings and present PassGRPO (Passage-level Group Relative Policy Optimization), an enhanced GRPO variant that executes policy updates at passage granularity to produce structurally coherent generations. By establishing frame-level reward diagnostics and passage-wise gradient updating, our framework lays a precedent for targeted music revision, localized inpainting, and fine-grained interactive editing. We make our audio samples available \href{http://143.89.224.8:8080/}{here}.


\end{abstract}
\section{Introduction}

Recent generative models have made it possible for end-to-end synthesis of high-fidelity, musically coherent compositions~\citep{Agostinelli2023MusicLM, Evans2024StableAO, yuan2025yuescalingopenfoundation, lei2025levohighqualitysonggeneration}.
Evaluating these systems, however, requires more than an assessment of overall audio quality. Musical judgments depend on events distributed across time, including motif development, rhythmic continuity, harmonic transitions, and the relationship between local passages and larger-scale structure. A single track-level score does not explicitly reveal where a generation becomes compelling, loses coherence, or recovers from a local defect. Consequently, a static sequence-level score does not explicitly indicate where quality improves or deteriorates, or how individual passages contribute to the overall assessment.

This limitation affects both evaluation and post-training alignment algorithms, such as Reinforcement Learning from Human Feedback (RLHF) and Group-Relative Policy Optimization (GRPO).
Such approaches rely on global outcome rewards assigned at the full-song level, unable to provide sufficient dense supervision for token- or segment-level optimization.
Consequently, attributing an overall judgment to particular passages remains difficult, especially when acceptable and problematic regions coexist within the same track. Temporally resolved feedback offers a complementary source of information for reward-guided decoding and policy optimization.

Our approach is motivated by intermediate-state evaluation in computer Go. AlphaGo learns a value network from self-play outcomes to assess positions before a game terminates via temporal difference (TD) learning.~\citep{silver_mastering_2016}.
Music generation presents a structural parallel: by predicting the probability that a partial audio prefix will evolve into a high-quality piece, we can formulate a continuous process reward that respects musical temporality without relying on dense, expensive human step-by-step annotations.
We therefore use this analogy to motivate prefix evaluation, without assuming that subjective musical judgments constitute calibrated winning probabilities.

We introduce MusicGo, a causal music \textbf{Process Reward Model (PRM)}.
Unlike conventional \textbf{Outcome Reward Models (ORMs)} that score an audio track holistically, a music PRM provides continuous, causal feedback $r(c, x_{\le t})$ for a partial audio sequence $x_{\le t}$ given prompt $c$.
It measures the margin by which a musical prefix can be successfully extended into a coherent full composition.
By capturing transient quality fluctuations—such as acoustic degradation, rhythmic drift, or harmonic collapse—music process reward converts coarse sequence-level evaluation into fine-grained temporal supervision. Our contributions are threefold:
\begin{itemize}[leftmargin=*]
    \item \textbf{MusicGo}: We introduce a process reward framework that leverages temporal difference learning on both coarse outcome labels and fine-grained annotations, deriving dense temporal reward signals without requiring dense step-by-step supervision.
    \item \textbf{MusPR}: We construct a benchmark dataset comprising $36{,}098$ pieces with binary quality labels and $1{,}274$ tracks with fine-grained frame-level annotations (highlight/degradation spans, overall quality, and individual preferences) for training and validating music process reward models.
    \item \textbf{PassGRPO}: We propose \textbf{PassGRPO}, a passage-granularity GRPO variant that fosters structurally coherent generation, and evaluate its use of MusicGo in offline and online RL settings. Furthermore, we showcase MusicGo's potential in segment-level rewriting, offering a paradigm for interactive human-AI co-creation while maintaining global contextual continuity.

\end{itemize}
\section{Related Work}

\paragraph{Music Evaluation and Music Reward Model}
Music evaluation has progressed from hand-crafted, reference-free audio descriptors toward reference-based metrics, multimodal embedding representations, and learned song-level evaluators. Conventional metrics assess specific dimensions of musicality—such as pitch and rhythmic regularity, tonal consistency, and structural self-similarity—as well as audio fidelity and text-audio alignment~\citep{RecentAdvances, wang2023reviewintelligentmusicgeneration}. Modern approaches further leverage learned audio-language representations and distributional comparisons to evaluate generated music against reference corpora~\citep{kilgour2019frechetaudiodistancemetric}. While providing reproducible diagnostics, these methods assess complementary aspects of musical quality: reference-based metrics are highly sensitive to the composition of reference distributions~\citep{kilgour2019frechetaudiodistancemetric}, whereas reference-free statistical metrics often capture surface regularity while may not fully reflect long-range structure, expressive development, and perceptual preference. 

To provide a unified evaluation across multiple holistic quality dimensions, learned song-level evaluators and benchmarks have been introduced, including SongEval~\citep{yao2025songevalbenchmarkdatasetsong}, SongBench~\citep{wu2026songbenchfinegrainedmultiaspectbenchmark}, MusicEval~\citep{liu2025musicevalgenerativemusicdataset}, and AudioBox~\citep{vyas2023audioboxunifiedaudiogeneration, RecentAdvances, kim2026tunejuryopenmetricimproving, wang2023reviewintelligentmusicgeneration}. Nevertheless, these systems primarily output aggregate, track-level quality scores. Due to the lack of explicit temporal resolution, their aggregate outputs do not directly supply temporally localized rewards for autoregressive generation.

\paragraph{Generative Process Reward}
Process Reward Models (PRMs) shift supervision from final outcomes to intermediate generative steps, facilitating error localization, search guidance, and iterative correction~\citep{zheng2026surveyprocessrewardmodels}. This paradigm has proven effective in mathematical reasoning and code generation, where intermediate steps align with verifiable objective ground truths (e.g., derivational constraints or execution and unit-test feedback)~\citep{zhang2026funprmfunctionasstepprocessreward, lin2025rpmmctsknowledgeretrievalprocessreward, li-etal-2025-codeprm}. Beyond symbolic domain reasoning, recent multimodal studies extend process supervision to visual generation by verifying intermediate reasoning trajectories, employing visual programs, or assigning feedback across diffusion timesteps~\citep{guo2025generateimagescotlets, gao2025benchmarkingmultimodalcotreward, lin2025reasoningphysicalvideogeneration}. Furthermore, to enhance long-horizon consistency and scalability, recent architectures reformulate reward prediction into generative QA tasks to mitigate reward hacking~\citep{wu2025rewarddance}, or optimize context selection via policy optimization for long video generation~\citep{fang2025inflvgreinforceinferencetimeconsistent}.

Despite these advances, process supervision beyond language reasoning remains underexplored, as existing methods rely heavily on task-specific representations, domain mechanics (e.g., diffusion timesteps), or external visual verifiers. Applying PRMs to music generation poses distinct challenges: open-ended compositions lack canonical trajectories, local validity does not guarantee global quality, and opposing sequences share minimal token overlap. Consequently, exact-answer rollouts and preference-tree constructions from symbolic reasoning cannot be directly applied, highlighting the need for temporally localized, preference-grounded process supervision in audio generation.


\begin{figure}[htbp]   
    \centering
    \includegraphics[width=1\textwidth]{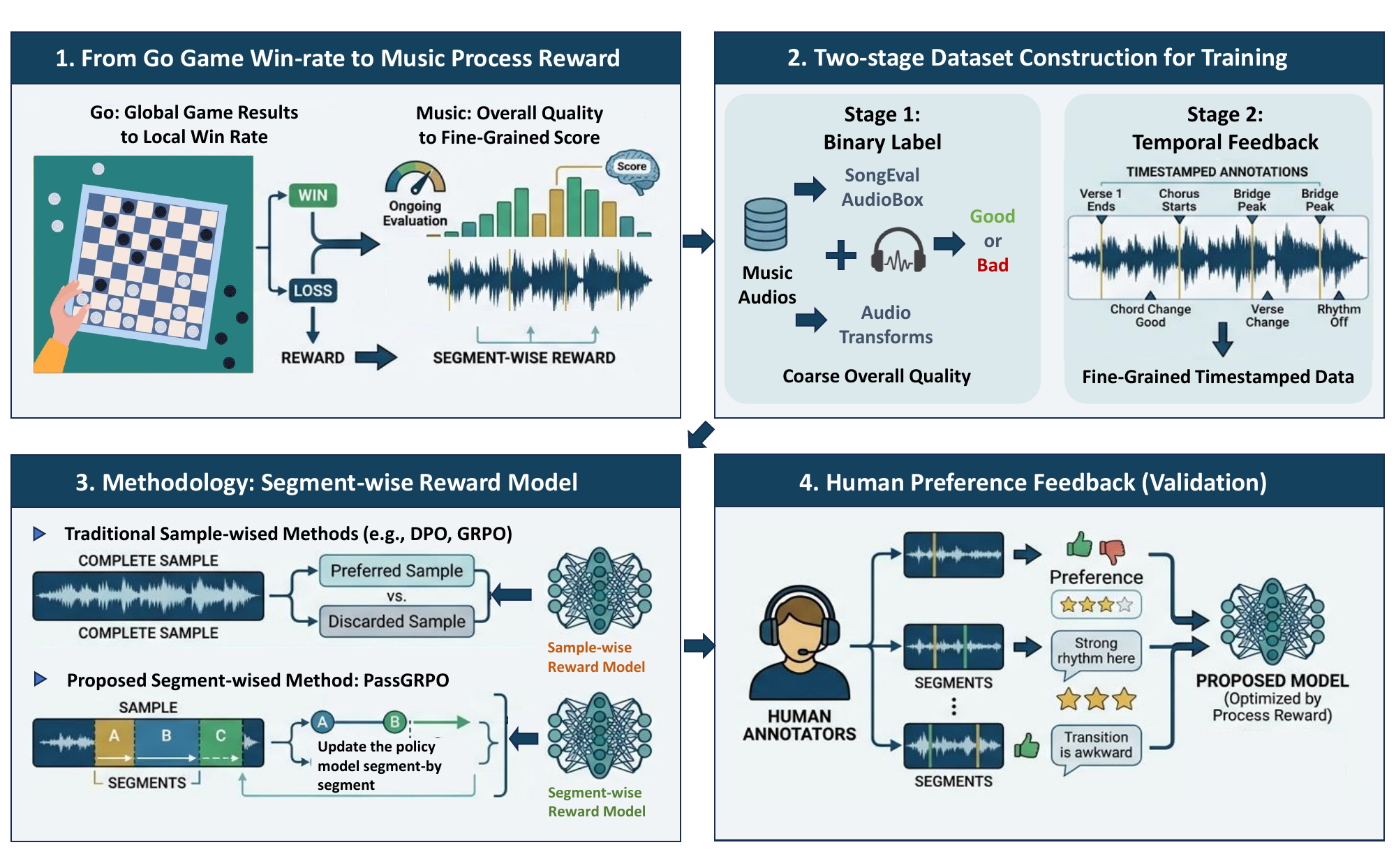}  
    \caption{Overview of the whole process of formulating the problem of music process reward.}
    \label{fig:your-label}
\end{figure}

\section{Dataset Construction}
\label{sec:data_construction}

We construct \textbf{MusPR}, a dataset of 36,098 tracks built through a two-stage pipeline: \textbf{Stage~I} provides coarse-grained, song-level quality labels across diverse sources, while \textbf{Stage~II} equips a 1,274-track subset with fine-grained, timestamped human feedback. All audio tracks are encoded via the shared tokenizer (Section~\ref{sec:method-MusicGo}), with conditioning information, label provenance, and temporal annotations stored in a unified manifest.

\paragraph{Stage~I: Coarse-grained quality supervision.}
To capture broad quality extremes, we collect real-world recordings and outputs from Suno (Muse; \citealp{jiang2026muse}), ACE-Step~1.5~\citep{gong2026ace}, and HeartMuLa~\citep{yang2026heartmula}. High- and low-confidence tracks are isolated using aggregated assessments from SongEval~\citep{yao2025songeval} and Audiobox Aesthetics~\citep{tjandra2025meta}, while intermediate tracks are pseudo-labeled via a human-rated seed set. Crucially, quality labels are assigned based on track characteristics rather than data sources. To enrich negative coverage, we apply time-/frequency-domain perturbations and continuation-based structural disruptions, retaining verified failures as targeted negative samples with timestamped transformation boundaries.

\paragraph{Stage~II: Fine-grained human feedback.}
To collect dense temporal signals, human annotators log timestamped highlights and degradations during live playback on a dedicated platform. Nearby events are clustered and assigned musicological tags covering composition, performance, arrangement, or audio quality, complemented by global ratings for personal preference and production quality. Unmarked regions remain unannotated. Complete platform architecture and annotation calibration details are provided in Appendix~\ref{sec:app-stage2-data}.



\paragraph{Process Data Transformation}
Temporal annotations are converted into win-rate targets aligned with the audio codec sequence. In Stage~I and Stage~II, degradation intervals and clustered $\mathrm{highlight}$/$\mathrm{degradation}$ events are mapped from seconds onto codec sequence $x$ as temporal envelopes $s, h \in [0, 1]^{T}$, where $s_t$ lowers and $h_t$ raises the win-rate targets. The polarity of the target at the Track-level is provided by binary labels $y \in \{0, 1\}$ in Stage~I and calibrated slider targets $V_T$ in Stage~II.

To normalize heterogeneous raw slider ratings $q \in [-1, 1]$ while preserving original polarities ($q \ge 0$ for highlights, $q < 0$ for degradations), we avoid standard $z$-score normalization and instead apply a sign preservation scale per annotator $a$:
\begin{equation}
  \sigma_a = \max\bigl(\mathrm{P}_{95}(\lvert q\rvert;\, a),\, 0.25\bigr), \qquad \tilde{q} = \mathrm{clip}(q/\sigma_a, -1, 1), \qquad V_T = \tfrac{1}{2}(1+\tilde{q}).
  \label{eq:mos-vt}
\end{equation}
This ensures that $q=0$ aligns with $V_T=1/2$, matching both the classification limit $y$ and the evaluation threshold $w_T \ge 1/2$. Finally, a monotonic baseline interpolates from $1/2$ to $V_T$ with local $\mathrm{highlight}$/$\mathrm{degradation}$ residuals, pinning the terminal token target to $V_T$, constructing the dataset $\mathcal{D}_{\mathrm{I}}$ and $\mathcal{D}_{\mathrm{II}}$.



\section{MusicGo: Trajectory Win-Rate Reward Model}
\label{sec:method-MusicGo}
\paragraph{Generation and reward-model backbones.}\label{par:music_generation_models}

Our policy model is built upon a 1B-parameter music generation backbone. It comprises three primary components: a trainable Llama-based~\cite{touvron2023llama2openfoundation, grattafiori2024llama3herdmodels} language model, along with the frozen tokenizer and detokenizer inherited from LeVo~\cite{lei2025levohighqualitysonggeneration}. Furthermore, MusicGo adopts the same architectural design as the policy model. This decision stems from the rationale that pre-trained generative priors facilitate stable, frame-level contribution learning across the entire audio sequence. Details of the music generation model are shown in the Appendix~\ref{sec:app-generation}.

\paragraph{Trajectory win-rate prediction.}
Let $\pi_\theta$ denote an autoregressive audio language model generating discrete codec tokens $x = (x_1, \ldots, x_T) \in \mathcal{V}^T$ conditioned on prompt $c$. 
To provide granular feedback, a process reward model (MusicGo) must be \emph{causal}---where $r(c, x_{\le t})$ depends strictly on observed prefixes---and \emph{temporally localized}, capturing localized quality drops and recoveries rather than collapsing credit into a single terminal scalar.

We propose MusicGo, a trajectory win-rate reward model $r_\phi$ outputting local win rates $w_t = \sigma(u_t) \in (0,1)$ at frame $t$, with neutral prior $w_{\mathrm{BOS}} = 1/2$. The model is trained in two progressive stages: Stage~I acquires coarse global quality with limited temporal sensitivity from synthetic noise, while Stage~II aligns $r_\phi$ with human preference annotations.

\subsection{Stage I: Coarse Supervision}
We partition sequence $x$ into $g$-frame segments with endpoints $e_s = \min(sg, T)$ ($s \in \{1,\dots,S\}$) and $e_0 \triangleq 0$. Segment increments $\Delta_s = w_{e_s} - w_{e_{s-1}}$ track local degradation ($\Delta_s < 0$) or recovery ($\Delta_s > 0$).

Stage~I constructs a paired dataset $\mathcal{D}_{\mathrm{I}}$ of clean sequences $x$ and synthetically degraded variants $x'$, paired with global quality labels $y \in \{0, 1\}$ and frame-aligned degradation envelopes $s_t \in [0, 1]$. We optimize a joint objective to obtain parameter set $\phi_{\mathrm{I}}^\star$:
\begin{equation}
\mathcal{L}_{\mathrm{I}} = \lambda_{\mathrm{align}}\mathcal{L}_{\mathrm{align}} + \lambda_{\mathrm{soft}}\mathcal{L}_{\mathrm{soft}} + \lambda_{\mathrm{pair}}\mathcal{L}_{\mathrm{pair}} + \lambda_{\mathrm{CE}}\mathcal{L}_{\mathrm{CE}} + \lambda_{\mathrm{reg}}\mathcal{L}_{\mathrm{reg}}.
\label{eq:l-stage1}
\end{equation}

\textbf{Loss Formulation.}
(1) \textit{Alignment Loss} $\mathcal{L}_{\mathrm{align}} = \mathbb{E} [ \mathbb{I}_{\{y=1\}} [\frac{1}{2} - w_T]_+^2 + \mathbb{I}_{\{y=0\}} [w_T - \frac{1}{2}]_+^2 + (w_T - w_{T-g})^2 ]$ enforces terminal polarity and boundary continuity.
(2) \textit{Classification Loss} $\mathcal{L}_{\mathrm{CE}} = \mathbb{E}[-\log p_\phi(y\mid c,x)]$ trains a global head on pooled audio hidden states.
(3) \textit{Pairwise Loss} $\mathcal{L}_{\mathrm{pair}} = [\bar{w}_T^- - \bar{w}_T^+ + m]_+$ maintains a margin $m$ between terminal win rates of clean and degraded sequences.
(4) \textit{Soft Ceiling Loss} $\mathcal{L}_{\mathrm{soft}}$ penalizes scores exceeding an envelope-bounded threshold:
\begin{equation}
\mathcal{L}_{\mathrm{soft}} = \mathbb{E} \left[ \frac{\sum_{t=1}^T s_t \left[w_t - (\bar{w}_{\mathrm{ref}} - \alpha s_t)\right]_+^2}{\sum_{t=1}^T s_t + \epsilon} \right],
\label{eq:l-soft}
\end{equation}
where reference $\bar{w}_{\mathrm{ref}} = \operatorname{sg}\left(\frac{1}{\lvert\mathcal{S}_{\mathrm{pre}}\rvert}\sum_{s\in\mathcal{S}_{\mathrm{pre}}} w_{e_s}\right)$ averages boundary scores across pre-degradation segments $\mathcal{S}_{\mathrm{pre}}$.

\textbf{Regularization.}
$\mathcal{L}_{\mathrm{reg}} = \lambda_{\mathrm{shape}}\mathcal{L}_{\mathrm{shape}} + \lambda_{\mathrm{TD}}\mathcal{L}_{\mathrm{TD}} + \lambda_{\mathrm{sv}}\mathcal{L}_{\mathrm{sv}}$.
Here, $\mathcal{L}_{\mathrm{shape}}$ smooths clean frames by penalizing token-level total variation, intra-segment oscillation, and frequent sign changes in $\Delta_s$. $\mathcal{L}_{\mathrm{TD}} = \mathbb{E}[\frac{1}{S-1}\sum_{s=2}^{S}(w_{e_{s-1}}-\gamma\,\operatorname{sg}(w_{e_s}))^2]$ enforces discounted temporal consistency across adjacent segment boundaries. Finally, $\mathcal{L}_{\mathrm{sv}} = \mathbb{E}[\frac{1}{S}\sum_{s=1}^{S}\lvert\nu_s-\operatorname{sg}(w_{e_s})\rvert]$ fits a auxiliary segment-value head $\nu_s=f_\phi^{\mathrm{sv}}(\bar{h}_s)$. Hyperparameter details are provided in Appendix~\ref{sec:appendix_hyperparams}.

\subsection{Stage II: Human Process Alignment}
While synthetic transformations grant acoustic sensitivity, they fail to model complex generational artifacts. Stage~II fine-tunes $\phi_{\mathrm{I}}^\star$ on human annotations comprising localized degradation ($s_t$) and highlight ($h_t$) envelopes. We optimize $\mathcal{L}_{\mathrm{II}} = \mathcal{L}_{\mathrm{I}} + \lambda_{\mathrm{H}}\mathcal{L}_{\mathrm{H}}$, where $\mathcal{L}_{\mathrm{H}}$ imposes a symmetric lower floor on highlight passages:
\begin{equation}
  \mathcal{L}_{\mathrm{H}} = \mathbb{E} \left[ \frac{\sum_{t=1}^T h_t \left[(\bar{w}_{\mathrm{ref}} + \alpha' h_t) - w_t\right]_+^2}{\sum_{t=1}^T h_t + \epsilon} \right].
  \label{eq:l-highlight}
\end{equation}
Stage~II retains the Stage~I objective, including the pairwise and TD terms. The work-quality rating defines the terminal reference $V_T$ and its polarity supplies binary quality supervision; the human degradation and highlight envelopes provide local constraints. The bounded causal prefix score $w_t$ is a quality estimate, not a Bradley--Terry preference probability. The TD term is a discounted temporal-consistency regularizer rather than a conventional Bellman return-estimation objective.
The optimal parameters $\phi_{\mathrm{II}}^\star$ are frozen to serve as the MusicGo $r_{\phi_{\mathrm{II}}^\star}$ in policy optimization.

\section{Policy Optimization Methods}
\label{sec:policy-optimization}




\subsection{Sequence-Level Preference Baseline: TDPO}
\label{sec:tdpo}
We adopt Token-level Direct Preference Optimization (TDPO; \citealp{zeng2024token}) as a preference-based alignment baseline for music generation. TDPO constructs a token-aware objective from sequence-level preference pairs by incorporating sequential forward-KL corrections. This enables direct policy optimization without an explicit reward or value model, while its trajectory-wise correction regularizes policy deviations along both preferred and dispreferred sequences.

Given a prompt $c$ and a preferred-dispreferred pair of music token sequences $(x^{+},x^{-})$, we compute their policy-to-reference log-probability ratios and the forward KL divergences accumulated along each sequence.
\begin{align}
\ell_\theta(c,x)
&= \sum_{t=1}^{|x|}
\log \frac{\pi_\theta(x_t \mid c,x_{<t})}
{\pi_{\mathrm{ref}}(x_t \mid c,x_{<t})}, \\
K_\theta(c,x)
&= \sum_{t=1}^{|x|}
D_{\mathrm{KL}}\!\left(
\pi_{\mathrm{ref}}(\cdot \mid c,x_{<t})
\,\|\, \pi_\theta(\cdot \mid c,x_{<t})
\right),
\end{align}
where $\pi_{\mathrm{ref}}$ is the frozen reference policy. The resulting objective is
\begin{equation}
\label{eq:music_tdpo}
\begin{aligned}
\mathcal{L}_{\mathrm{TDPO}}
&= -\mathbb{E}_{(c,x^{+},x^{-})\sim\mathcal{D}_{\mathrm{pref}}}
\left[\log \sigma\!\left(
\beta \left[
\ell_\theta(c,x^{+})-\ell_\theta(c,x^{-})
-\alpha \Delta K_\theta
\right]\right)\right], \\
\Delta K_\theta
&= K_\theta(c,x^{-})
-\operatorname{sg}\!\left[K_\theta(c,x^{+})\right],
\end{aligned}
\end{equation}
where $\operatorname{sg}[\cdot]$ denotes the stop-gradient operator, $\beta$ controls the scale of the preference logits, and $\alpha$ determines the strength of the sequential KL correction.

TDPO therefore provides a sequence-preference baseline that directly optimizes the policy without training an explicit reward or value model. For music generation, it encourages preferred sequence patterns while constraining deviations from the reference generator. However, its supervision remains defined over complete preferred--dispreferred track
pairs: it neither estimates the evolving quality of an audio prefix nor explicitly localizes quality changes to individual musical passages.

\subsection{Process-Reward Baseline: Process GRPO}
\label{sec:process-grpo}

Unlike TDPO, Process GRPO uses the frozen MusicGo model to derive temporally localized rewards from the win-rate trajectory. However, it still postpones policy optimization until complete trajectories have been sampled.

We optimize the policy $\pi_\theta$ against a frozen Stage~II MusicGo $r_{\phi_{\mathrm{II}}^\star}$, using a frozen copy of the supervised music LM as the reference policy $\pi_{\mathrm{ref}}$. Below, we outline Process GRPO as our primary baseline and present \textbf{PassGRPO}, which redefines the temporal unit of policy optimization at the level of contiguous musical passages.

Process GRPO adapts the process-supervision framework of DeepSeekMath~\citep{shao2024deepseekmathpushinglimitsmathematical} to long-form audio generation. Given a group of $G$ complete sequence completions $\{x^{(i)}\}_{i=1}^G$ sampled from prompt $c$, step rewards are defined as win-rate increments across a coarse grid of step size $L$. Starting from a neutral onset prior $w_{e_0} \triangleq 1/2$, the step reward $r_k^{(i)}$ at step boundary $e_k = \min(kL, T)$ is given by:
\begin{equation}
  r_k^{(i)} = w_{e_k}^{(i)} - w_{e_{k-1}}^{(i)}.
  \label{eq:proc-step-reward}
\end{equation}
These step rewards are standardized across all steps and completions within the group to obtain $\tilde{r}_k^{(i)}$. The token-level advantage $\hat{A}_{i,t}$ is then computed as the return of future steps:
\begin{equation}
  \hat{A}_{i,t} = \sum_{k: e_k \ge t} \tilde{r}^{(i)}_k.
  \label{eq:proc-adv}
\end{equation}
Finally, a single post-hoc GRPO gradient step is applied across the full sequence with a per-token KL divergence penalty ($\beta = 0.02$).

\subsection{Proposed Passage-Level Optimization: PassGRPO}
\label{sec:passgrpo}

PassGRPO further departs from this post-hoc optimization paradigm by interleaving passage generation, reward evaluation, and policy updates.

Instead of delaying optimization until full trajectories are completed, \textbf{PassGRPO} performs online policy updates over local passages of length $L$ (Algorithm~\ref{alg:passgrpo}). This enables the reward model to use passage-level feedback before the full trajectory is completed, dynamically updating $\theta$ at each passage boundary.

We define block increments on a fine-grained grid stride $g$ as $\delta^{(g)}_{s} = w_{e_s} - w_{e_{s-1}}$, anchored by the initial audio win rate $w_{e_0} \triangleq w_1$. Given an existing prefix $p^{(k)}$, iteration $k$ samples $G$ candidate continuations of length $L$, denoting the newly generated token set as $\mathcal{U}_i$. The passage-level quality scalar $R_i$ is computed as the average win rate over $\mathcal{U}_i$:
\begin{equation}
  R_i = \frac{1}{\lvert\mathcal{U}_i\rvert} \sum_{t\in\mathcal{U}_i} w^{(i)}_{t}.
  \label{eq:pass-inner-R}
\end{equation}
To construct token advantages, the passage scalars $R_i$ are standardized across the candidate group to yield $\tilde{R}_i$. Concurrently, local increments $\delta^{(g,i)}_t$ evaluated on a fine grid ($g = 25$, corresponding to $1\,\mathrm{s}$) are standardized within each sequence to yield $\tilde{\delta}^{(i)}_t$. For any token $t \in \mathcal{U}_i$, the advantage is formulated as an equal combination of both metrics:
\begin{equation}
  \hat{A}_{i,t} = \frac{1}{2} \tilde{R}_{i} + \frac{1}{2} \tilde{\delta}^{(i)}_{t}.
  \label{eq:pass-adv}
\end{equation}
An immediate policy gradient update ($\beta_{\mathrm{in}} = 0.08$) is applied exclusively to $\mathcal{U}_i$. To retain exploration during continuation selection, we mix score-based sampling with uniform sampling, the prefix for the next iteration $p^{(k+1)} = p^{(k)} \Vert u^{(i^{\star})}$ is drawn using an $\varepsilon$-greedy soft-max distribution over $R_i$:
\begin{equation}
  \pi_{\mathrm{cont}}(i) = (1-\varepsilon) \frac{\exp((R_i - R_{\max})/\tau)}{\sum_{j=1}^{G} \exp((R_j - R_{\max})/\tau)} + \frac{\varepsilon}{G},
  \label{eq:cont-softmax}
\end{equation}
where $R_{\max} = \max_j R_j$, and hyperparameters are set to $(\tau, \varepsilon) = (0.4, 0.15)$.

Once the trajectory terminates, the final candidate group is reused without additional sampling for a holistic song-level GRPO step ($\beta = 0.02$). The song-level scalar combines the terminal score $w_T^{(i)}$ with mean $L$-grid increments $\Delta^{(L,i)}_k$:
\begin{equation}
  R^{\mathrm{song}}_{i} = w_{T}^{(i)} + \frac{1}{2} \mathrm{mean}_{k}\Delta^{(L,i)}_{k} + \frac{1}{2} \mathrm{mean}_{k}\bigl[\Delta^{(L,i)}_{k}\bigr]_+.
  \label{eq:pass-song-R}
\end{equation}
Song-level token advantages are formed by evaluating Eq.~\eqref{eq:pass-adv} with $R_i \leftarrow R^{\mathrm{song}}_{i}$ and $L$-grid increments standardized across the entire track.


\begin{figure}[htbp]   
    \centering
    \includegraphics[width=1\textwidth]{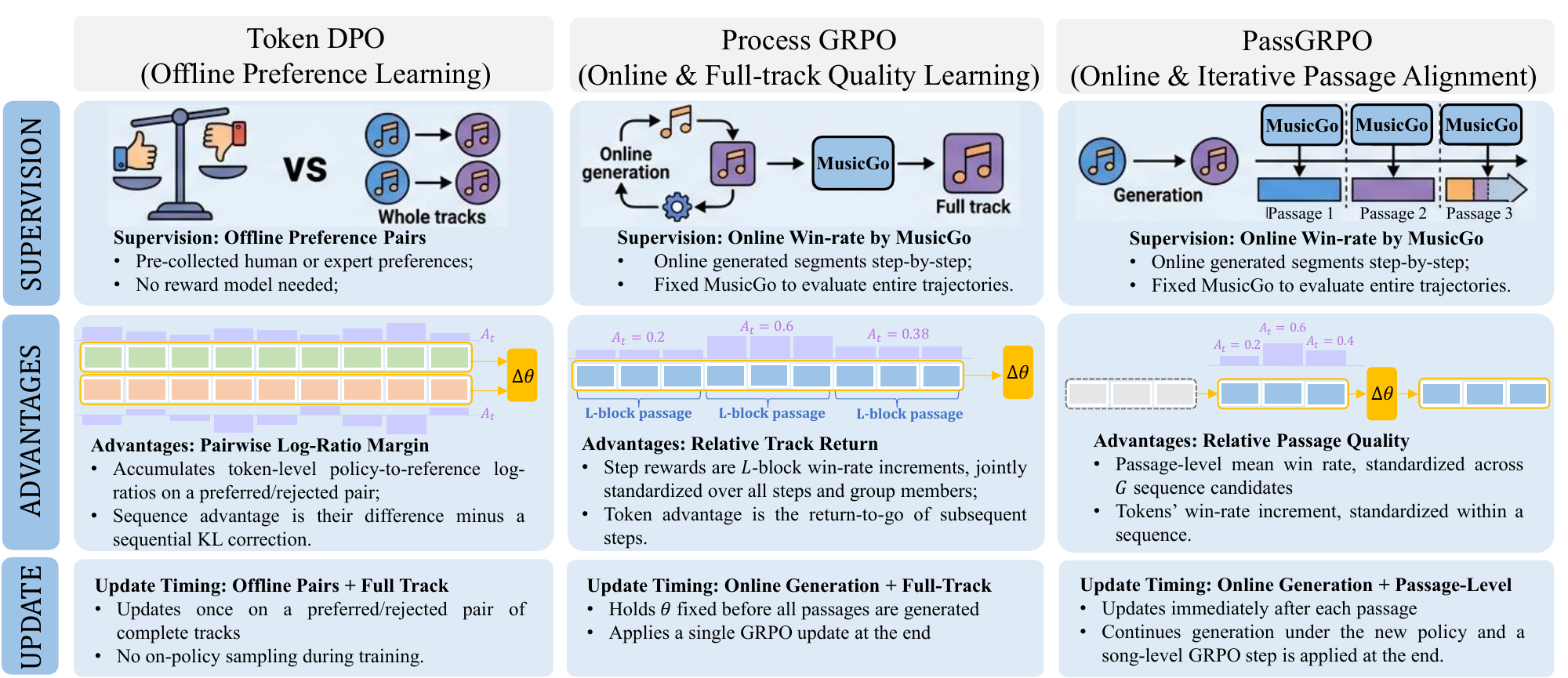}  
    \caption{Comparison of different token-level policy updating methodologies.}
    \label{fig:method_comparison}
\end{figure}




\section{Experiments}
\label{sec:experiments}

All prompts are drawn from MusPR’s validation pool, comprising three subsets: \textbf{MusPR-S2-Eval} evaluates process-label prediction accuracy, \textbf{MusPR-GenEval} benchmarks full-song generation, and \textbf{MusPR-RewriteEval} provides a hard evaluation set for local audio editing. Unless specified, all methods are compared against the baseline generator $\text{B0}$ (Section~\ref{sec:method-MusicGo}), using offline inference-time steering, online RL, or continue-SFT. Evaluation relies on both automatic metrics (e.g., SongEval, Table~\ref{tab:objective_metrics}) and blinded subjective A/B listening tests—our primary metric to faithfully capture human auditory preference.




\subsection{Reward Model Evaluation}
On the held-out MusPR-S2-Eval set ($n=60$), the pooled Stage-II MusicGo used for RL assigns higher mean scores to human-annotated highlights than to degradations (Table~\ref{tab:region_scores}). The difference in means is 0.259, indicating region-level score discrimination. Precise event localization remains challenging; these aggregate scores do not establish accurate event boundaries.
\begin{table}[t]
\centering
\caption{Region-level scores on MusPR-S2-Eval (60 tracks). Intervals are reported 95\% confidence intervals for each mean, not for their difference.}
\label{tab:region_scores}
\begin{tabular}{lcc}\toprule
Region & Mean score & 95\% CI \\ \midrule
Highlight & 0.655 & [0.624, 0.686] \\
Degradation & 0.396 & [0.375, 0.413] \\ \bottomrule
\end{tabular}
\end{table}

\subsubsection{Supervision and Temporal Regularization Ablations}
To assess the contribution of TD regularization, we remove only the TD term while retaining the other training objectives and downstream generation settings. As reported in Table~\ref{tab:ab}, in 192 listening judgments, the TD variant receives 93 wins, 58 losses and 41 ties. Among non-tied judgments, its preference rate is 61.59\% (95\% listener-clustered bootstrap CI: [52.87\%, 69.33\%]; track-clustered CI: [54.93\%, 67.74\%]). This supports the contribution of discounted temporal consistency in the tested configuration, without establishing superiority over conventional smoothing or Bellman-based learning.

\subsection{Offline Reward-Guided Sampling}
\label{sec:exp-offline}
We first assess whether test-time reward steering can enhance quality without updating model weights, comparing sequence-level selection (Best-of-4) against fine-grained prefix rescoring (SBR-mean).

As shown in Table~\ref{tab:offline}, automatic SongEval changes are small. Best-of-4 loses more often than it wins against B0, whereas both SBR-mean variants win more often than they lose. These results support prefix-level rescoring in the tested settings, rather than a universal advantage over sequence-level selection.

\begin{table}[t]
  \centering
  \small
  \caption{Offline reward-guided sampling on MusPR-GenEval with frozen B0. 
    $\Delta$ and SE wins are reported relative to B0. 
    AB win/lose/tie percentages (\%) denotes comparison against B0 on the MusPR-GenEval evaluation subset.}
  \label{tab:offline}
  \begin{tabular}{l cccc}
    \toprule
    Method & SE & $\Delta$ vs.\ B0 & SE Win vs.\ B0 & AB win/lose/tie \\
    \midrule
    B0
      & $3.882$ & --- & --- & --- \\
    Best-of-4 ($w_T$)
      & $\mathbf{3.903}$ & $\mathbf{+0.021}$ & $\mathbf{56.0\%}$ & $24.14 / 54.74 / 21.12$ \\
    SBR-mean (Stage-I MusicGo)
      & $3.827$ & $-0.056$ & $46.0\%$ & $\textbf{66.67} / 25.00 / 8.33$ \\
    SBR-mean (Stage-II MusicGo)
      & $3.872$ & $-0.011$ & $48.0\%$ & $\textbf{55.74} / 24.68 / 19.57$ \\
    \bottomrule
  \end{tabular}
\end{table}

\subsection{Online Policy Optimization}
\label{sec:exp-online}

We evaluate parameter-updating online policies across token-level preference learning (Token DPO), sequence DPO, scalar outcome RL (Sample GRPO), and process supervision models (PassGRPO and Process GRPO).

Results in Tables~\ref{tab:online} and \ref{tab:ab} show configuration-dependent outcomes. Token DPO underperforms B0 on SongEval in the tested setting. Process supervision improves human preference in selected comparisons, but does not uniformly outperform outcome supervision. Stage-II rewards and passage-level updates likewise do not consistently improve all configurations. The direct comparison between Stage-II PassGRPO and Process GRPO ($L=400$) favors PassGRPO, with 234 wins, 94 losses and 24 ties across 352 judgments from 16 listeners on 24 tracks. The all-judgment win rate is 66.48\% (95\% listener-clustered bootstrap CI: [61.93\%, 71.02\%]; track-clustered CI: [61.65\%, 71.02\%]).

\begin{table}[t]
  \centering
  \small
  \caption{Online policy optimization on MusPR-GenEval under unsteered decoding. $\Delta$ denotes SE gain and AB win/lose/tie (\%) denotes the comparison against B0.}
  \label{tab:online}
  \begin{tabular}{l cccc}
    \toprule
    Method & SE & $\Delta$ & SE Win (\%) & AB win/lose/tie (\%) \\
    \midrule
    Token DPO
      & $3.621$ & $-0.261$ & $36.0$ & -- \\
    Sample DPO
      & $3.848$ & $-0.035$ & $54.0$ & $\textbf{51.89}/41.08/7.03$ \\
    Sample GRPO ($w_T$, Stage-I)
      & $3.868$ & $-0.014$ & $38.0$ & $\textbf{59.78}/21.79/18.44$ \\
    Process GRPO ($L{=}200$, Stage-I)
      & $3.902$ & $+0.020$ & $48.0$ & -- \\
    Process GRPO ($L{=}400$, Stage-I)
      & $\mathbf{3.910}$ & $\mathbf{+0.028}$ & $50.0$ & $\textbf{63.21}/32.12/4.66$ \\
    Process GRPO ($L{=}600$, Stage-I)
      & $3.786$ & $-0.096$ & $32.0$ & -- \\
    PassGRPO ($L{=}200$, Stage-I)
      & $3.906$ & $+0.024$ & $50.0$ & -- \\
    PassGRPO ($L{=}400$, Stage-I)
      & $3.910$ & $+0.027$ & $48.0$ & $\textbf{59.66}/16.31/24.03$ \\
    PassGRPO ($L{=}600$, Stage-I)
      & $3.867$ & $-0.015$ & $58.0$ & -- \\
    \midrule
    Process GRPO ($L{=}200$, Stage-II)
      & $3.873$ & $-0.009$ & $42.0$ & -- \\
    Process GRPO ($L{=}400$, Stage-II)
      & $3.884$ & $+0.002$ & $54.0$ & $\textbf{46.85}/39.76/13.39$ \\
    Process GRPO ($L{=}600$, Stage-II)
      & $\mathbf{3.927}$ & $\mathbf{+0.045}$ & $52.0$ & -- \\
    PassGRPO ($L{=}200$, Stage-II)
      & $3.911$ & $+0.028$ & $54.0$ & -- \\
    PassGRPO ($L{=}400$, Stage-II)
      & $3.871$ & $-0.012$ & $46.0$ & $\textbf{53.85}/36.69/9.47$ \\
    PassGRPO ($L{=}600$, Stage-II)
      & $3.861$ & $-0.021$ & $46.0$ & -- \\
    \bottomrule
  \end{tabular}
\end{table}

\begin{table}[t]
  \centering
  \small
  \caption{Pairwise A/B listening comparisons, including controlled ablations.
    Win/loss/tie percentages are reported for method $B$ against method $A$, including ties in the denominator. Direct comparisons against B0 are listed in Tables~\ref{tab:offline}--\ref{tab:online}. The TD rows denote downstream generation using the corresponding reward-model variants. Controlled ablations are described in the reward-model and policy-optimization sections.}
  \label{tab:ab}
  \begin{tabular}{ll c}
    \toprule
    $A$ & $B$ & $B$ win/lose/tie (\%) \\
    \midrule
    Process GRPO ($L{=}400$, Stage-II) & PassGRPO ($L{=}400$, Stage-II) & $\textbf{66.48}/26.70/6.82$ \\
    Sample GRPO ($w_T$, Stage-I) & PassGRPO ($L{=}400$, Stage-II) & $\textbf{58.33}/25.00/16.67$ \\
    Sample GRPO ($w_T$, Stage-I) & Process GRPO ($L{=}400$, Stage-II) & $41.67/41.67/16.67$ \\
    \midrule
    PassGRPO (Stage-I) & PassGRPO (Stage-II) & $\textbf{52.74}/39.04/8.22$ \\
    Process GRPO (Stage-I) & Process GRPO (Stage-II) & $\textbf{47.62}/42.86/9.52$ \\
    \midrule
    SBR-mean (Stage-II) & PassGRPO (Stage-II) & $\textbf{43.53}/32.94/23.53$ \\
    SBR-mean (Stage-II) & Process GRPO (Stage-II) & $\textbf{67.26}/30.95/1.79$ \\
    Best-of-4 & PassGRPO (Stage-II) & $\textbf{81.60}/9.60/8.80$ \\
    Best-of-4 & Process GRPO (Stage-II) & $\textbf{74.38}/17.36/8.26$ \\
    \midrule
    Token DPO & Sample DPO & $\textbf{58.33}/33.33/8.33$ \\
    Token DPO & Process GRPO (Stage-II) & $\textbf{50.00}/33.33/16.67$ \\
    \midrule
    \multicolumn{3}{l}{\textit{Controlled ablations}} \\
    Delayed-update PassGRPO & Full PassGRPO & $\textbf{48.44}/29.17/22.40$ \\
    MusicGo (no TD) & MusicGo (TD) & $\textbf{48.44}/30.21/21.35$ \\
    \bottomrule
  \end{tabular}
\end{table}

\subsubsection{Component-wise Ablation Studies}
To isolate update timing from reward-guided continuation selection, we compare full PassGRPO with a delayed-update variant that postpones passage-level updates until the complete track has been sampled. Both use the same frozen Stage-II MusicGo, 1,195 prompts, $G=4$, $L=400$, temperature 0.9, top-$k=50$, $\varepsilon=0.15$, $\tau=0.4$, learning rate $5\times10^{-7}$, one epoch, and KL coefficients $\beta_{\mathrm{in}}=0.08$ and $\beta=0.02$. As shown in Table~\ref{tab:ab}, full PassGRPO receives 93 wins, 56 losses and 43 ties across 192 judgments from eight listeners on 24 tracks. Its non-tie preference rate is 62.42\% (95\% listener-clustered bootstrap CI: [56.08\%, 68.63\%]; track-clustered CI: [54.48\%, 70.00\%]). The preference advantage supports immediate passage-level updates within the tested PassGRPO configuration, independently of changing the continuation-selection rule. It does not establish superiority over other temporal credit-assignment algorithms.

\subsubsection{Computational Cost and Optimization Analysis}
Full PassGRPO and delayed-update perform 22,791 and 22,386 optimizer steps, respectively (approximately 1.8\% difference). The comparison controls update timing procedurally but is not exactly compute matched. Process GRPO performs 1,195 optimizer steps in the corresponding training run; its comparison with PassGRPO is therefore a framework-level comparison rather than a matched-budget test. PPO+GAE with the same MusicGo rewards remains untested, so we do not claim superiority over general temporal credit-assignment methods.

\subsection{Individual Preference Alignment}
\label{sec:exp-personal}

We examine personalized preference optimization using annotator-specific MusicGo models and SBR-mean decoding. 
The pooled model achieves a reported terminal-label accuracy of 65\% on MusPR-S2-Eval ($n=60$), while individual checkpoints achieve 80\% on their respective holdouts (Table~\ref{tab:personal}). These distinct holdouts do not isolate the effect of personalization.

Personalized steering yields mixed listening results: annotator A loses more often than wins against B0, and annotators A and B tie in aggregate win and loss rates against the pooled model. The results motivate further study of individual preference rather than establishing consistent superiority.

\begin{table}[t]
  \centering
  \small
  \setlength{\tabcolsep}{8pt}
  \caption{Performance of personalized Stage-II MusicGo paired with SBR-mean on Gen-50. 
    Acc.\ denotes last-WR accuracy on individual MusicGo-S2-Eval holdouts. 
    AB metrics reflect that specific annotator's win / lose / tie (\%) against B0 and against the pooled Stage-II baseline.}
  \label{tab:personal}
  \begin{tabular}{@{}l cccccc@{}}
    \toprule
    Method & Acc. & SE & $\Delta$ & SE-win & AB vs. B0 & AB vs. Pooled \\
    \midrule
    Pooled
      & $65\%$ & $3.872$ & $-0.011$ & $48.0$ & $55.74/24.68/19.57$ & --- \\
    Ann.~A
      & $80\%$ & $3.891$ & $+0.008$ & $48.0$ & $33.33/41.67/25.00$ & $50.00/50.00/0.00$ \\
    Ann.~B
      & $80\%$ & $\mathbf{3.994}$ & $\mathbf{+0.111}$ & $\mathbf{64.0}$ & $50.00/41.67/8.33$ & $41.67/41.67/16.67$ \\
    Ann.~C
      & $80\%$ & $3.865$ & $-0.017$ & $52.0$ & $75.00/8.33/16.67$ & $50.00/25.00/25.00$ \\
    \bottomrule
  \end{tabular}
\end{table}

\subsection{Segment-Level Reward-Guided Rewriting}
\label{sec:exp-rewrite}

To fix local audio flaws without resampling entire tracks, we edit targeted spans of frozen $\text{B0}$ songs. On MusPR-RewriteEval, frozen MusicGo identifies the lowest-reward window, where $\text{B0}$-initialized policies draw $K{=}4$ candidates (Table~\ref{tab:rewrite}):
\begin{itemize}[leftmargin=*]
    \item \textbf{Continue-SFT} completes left-to-right from the window start without re-attaching the suffix; candidates are ranked by Last WR ($w_T$).
    \item \textbf{Cloze-SFT} performs Fill-In-the-Middle (FIM) restoration over a central hole ($25$--$100$ tokens) given frozen context; candidates are ranked by Join WR ($w_{t_1}$) at the post-edit boundary.
\end{itemize}

Table~\ref{tab:rewrite} compares reward-based, automatic, and independent human evaluations of segment-level rewriting. Continue-SFT improves Last WR from 0.596 to 0.680, whereas Cloze-SFT improves Join WR from 0.568 to 0.630. Under the separate token-splice protocol, Prefix infill achieves higher Join WR and RM Win than FIM with join-WR selection (0.585 vs. 0.556 and 86.0\% vs. 72.0\%, respectively).

Independent listening tests on 24 tracks with six listeners (144 judgments per comparison) reveal a different preference pattern: Continue-SFT achieves a human win rate of 58.33\% against the original and 54.86\% against Cloze-SFT. Cloze-SFT achieves 36.11\% wins against the original, compared with 34.03\% losses and 29.86\% ties. Despite its higher RM Win, Cloze-SFT does not exhibit a clear human preference advantage over the original. These results support reward-guided continuation under the evaluated settings and highlight the limitations of reward-model scores as proxies for perceptual quality. Human preferences for the token-splice variants and the perceptual quality of edit junctions in isolation remain unverified.

\begin{table}[htbp]
  \centering
  \small
  \caption{Segment-level rewriting on MusPR-RewriteEval ($K{=}4$).
    RM Win denotes reward-based wins against the corresponding original (Last WR for Continue and Join WR for Cloze/infill). Human Win denotes independent human wins against the corresponding original, including ties in the denominator (24 tracks, six listeners, 144 judgments per comparison). SE denotes SongEval. The two protocols have distinct baselines; dashes indicate unavailable or inapplicable results.}
  \label{tab:rewrite}
  \setlength{\tabcolsep}{3.5pt}
  \vspace{4pt}
  \resizebox{\linewidth}{!}{%
    \begin{tabular}{l cc cc c c c}
        \toprule
        Method 
          & Last WR & $\Delta_{\mathrm{last}}$ 
          & Join WR & $\Delta_{\mathrm{join}}$ 
          & RM Win & Human Win 
          & SE ($\Delta$) \\
        \midrule
        Original (lastmos) 
          & $0.596$ & --- 
          & $0.568$ & --- 
          & --- & ---
          & $3.642$ \\
        Continue-SFT 
          & $\mathbf{0.680}$ & $\mathbf{+0.083}$ 
          & $0.586$ & $+0.005$ 
          & $72.0\%$ & $58.33\%$
          & $3.606$ ($-0.036$) \\
        Cloze-SFT 
          & $0.593$ & $-0.003$ 
          & $\mathbf{0.630}$ & $\mathbf{+0.062}$ 
          & $80.0\%$ & $36.11\%$
          & $3.641$ ($-0.000$) \\
        \midrule
        Original (Stage-II MusicGo) 
          & $\mathbf{0.536}$ & --- 
          & $0.484$ & --- 
          & --- & ---
          & $3.668$ \\
        Prefix infill (Tier-1) 
          & $0.544$ & $+0.008$ 
          & $\mathbf{0.585}$ & $\mathbf{+0.101}$ 
          & $\mathbf{86.0\%}$ & ---
          & $3.660$ ($-0.008$) \\
        FIM + join-WR select 
          & $0.497$ & $-0.039$ 
          & $0.556$ & $+0.071$ 
          & $72.0\%$ & ---
          & $3.648$ ($-0.001$) \\
        \bottomrule
    \end{tabular}
  }
\end{table}

\section{Conclusion}
We investigate temporally resolved human feedback for autoregressive music generation through MusPR, MusicGo and PassGRPO. MusPR provides global and localized supervision, while MusicGo exhibits region-level score discrimination with limited precise event localization. Controlled listening comparisons support TD regularization and immediate passage-level updates in the evaluated settings. Reward-guided rewriting also shows configuration-dependent human preference gains. These findings motivate further study of supervision and optimization components, rather than establishing general superiority over existing RL algorithms.

\subsection*{Reproducibility statement}

To ensure the reproducibility of our findings, we provide complete implementation details throughout the paper and supplementary material. The detailed network architecture, hyperparameters, and training objectives are specified in methodology-related sections and Appendix~\ref{app:training_details}. All models and evaluation benchmarks used in this paper will be publicly accessible, with preprocessing and filtering protocols fully documented in Section~\ref{sec:experiments}.



\bibliography{iclr2027_conference}
\bibliographystyle{iclr2027_conference}

\appendix
\section*{Appendix}
\section{Music Generation Model}
\label{sec:app-generation}

This section details the architecture and pretraining recipe for B0, the foundational music generation checkpoint serving as the policy model throughout this work (Section~\ref{sec:method-MusicGo}).
The proposed MusicGo framework shares the same backbone architecture and is initialized directly from B0.

\subsection{Architecture and Tokenization}
B0 is a $1\text{B}$-parameter decoder-only Transformer belonging to the Llama family~\cite{touvron2023llama2openfoundation,grattafiori2024llama3herdmodels}.
It adopts a frozen tokenizer and detokenizer inherited from LeVo~\cite{lei2025levohighqualitysonggeneration}.
Table~\ref{tab:app-b0-arch} summarizes its detailed structural configuration.
The input embedding layer handles a $200{,}000$-token text vocabulary from Qwen2~\citep{yang2024qwen2technicalreport}.
In contrast, the language modeling head predicts exclusively over audio tokens ($32{,}775$ logits); consequently, lyric tokens are never treated as reconstruction targets during loss calculation.

Audio signals are represented via a single discrete codebook of size $32{,}768$ operating at a sampling rate of $25\,\mathrm{Hz}$ ($g=25$ tokens per second).
Special audio identifiers occupy the remaining output logit slots, including $\langle\mathrm{BOS}\rangle$, $\langle\mathrm{EOS}\rangle$, a text-mask token used for classifier-free guidance (CFG), and two fill-in-the-middle (FIM) boundary tokens reserved for the Cloze-SFT setting (Appendix~\ref{sec:app-rewriting}).
Text token IDs are shifted by a fixed scalar offset to avoid index collisions with the audio codebook.
The unified sequence layout during training is formatted as:
\begin{equation}
    z = \bigl(c_{\mathrm{tag}},\, c_{\mathrm{lyr}},\, \langle\mathrm{BOS}\rangle,\, x,\, \langle\mathrm{EOS}\rangle\bigr),
\end{equation}
where $c_{\mathrm{tag}}$ denotes a comma-separated style control string (\texttt{[tags:$\ldots$]}), and $c_{\mathrm{lyr}}$ represents lyric sentences interspersed with structural tags (e.g., intro, verse, chorus) reformatted into a semicolon-delimited sequence.
Rotary Position Embeddings (RoPE) are configured with a base frequency $\theta = 10{,}000$ over a maximum context length of $10{,}000$ tokens.

\begin{table}[htbp]
  \centering
  \small
  \caption{Architectural configuration of the pretrained music generation base model, B0.}
  \label{tab:app-b0-arch}
  \begin{tabular}{lc}
    \toprule
    Component & Value \\
    \midrule
    Parameters & $1\text{B}$ \\
    Hidden size / FFN intermediate size & $1536$ / $6144$ \\
    Number of layers & $18$ \\
    Attention / KV heads & $16$ / $8$ (GQA) \\
    Activation / Normalization & SiLU / RMSNorm ($\epsilon=10^{-6}$) \\
    Maximum context length & $10{,}000$ \\
    Text vocabulary size & $200{,}000$ \\
    Audio codebook size / LM head dimension & $32{,}768$ / $32{,}775$ \\
    Codec frame rate & $25\,\mathrm{Hz}$ \\
    Precision / Attention implementation & \texttt{bf16} / FlashAttention-2 \\
    \bottomrule
  \end{tabular}
\end{table}

\subsection{Pretraining Objective}
B0 is pretrained using standard teacher-forced next-token cross-entropy loss applied solely to audio sequence positions.
Specifically, the loss mask $m_t$ is set to $1$ for codec tokens and the $\langle\mathrm{EOS}\rangle$ token, and $0$ for the text prompt prefix and $\langle\mathrm{BOS}\rangle$.
Positions corresponding to non-audio tokens are assigned the ignore index in the cross-entropy computation.
Optimization is carried out using \texttt{bf16} mixed precision, gradient checkpointing, the AdamW optimizer, cosine learning rate decay, and DeepSpeed ZeRO-2.

To enable lyric-conditioned classifier-free guidance at inference time, conditioning inputs are randomly dropped during pretraining:
with a probability of $0.1$, $c_{\mathrm{tag}}$ is replaced by an empty tag string (\texttt{[tags:]}); independently, lyric token IDs are replaced with the text-mask token with $0.1$ probability; with another $0.1$ probability, the entire lyric span is fully masked out.
When training on tracks with synchronized timestamps, a contiguous lyric segment is sampled with high probability, and the corresponding audio slice (computed via $\text{start/end timestamps} \times 25\,\mathrm{Hz}$) is extracted as the target sequence. This strategy ensures that the model learns both full-song synthesis and section-level continuation.

\subsection{Decoding Protocol}
Unless stated otherwise, decoding of music generation model is conducted with a temperature of $0.8$ and a lyric CFG scale of $1.3$.
During unconditional forward passes for CFG, the text-mask ID is substituted for all lyric tokens while preserving $\langle\mathrm{BOS}\rangle$ and the audio prompt prefix.
A repetition penalty of $1.1$ is applied specifically during rewriting experiments.
All online policy search algorithms described in the main text are initialized from this frozen B0 checkpoint; the reference policy $\pi_{\mathrm{ref}}$ is kept continuously frozen as an identical copy.

\section{Music Rewriting Task}
\label{sec:app-rewriting}

Because full-song generation under online alignment exhibits minimal margin for improvement under standard evaluation metrics (Section~\ref{sec:exp-rewrite}), we design additional fine-tuning policies dedicated to local segment editing. Rather than regenerating the entire audio track, these policies edit lower-quality segments extracted from songs synthesized by the frozen B0 model.
MusPR-RewriteEval identifies target spans of $400$ tokens ($\approx 16\,\mathrm{s}$) buffered by $200$-token boundary margins, prioritized by the lowest mean score $w_t$ under pooled Stage-II MusicGo.
We fine-tune two supervised policies initialized from B0: Continue-SFT and Cloze-SFT, both trained on the curated clean human-recorded subset of MusPR.

\subsection{Training Data and Protocol}
We filter the dataset to retain Stage-I tracks whose identifiers originate exclusively from custom human-composed and synthetic data.
The resulting dataset is partitioned into a $98/2$ train/validation split using fixed random seed $3407$, yielding $14{,}700$ training and $300$ validation songs balanced across the three data sources.
The maximum sequence context is set to $16{,}384$.
Both rewriting policies are trained across four GPUs using Distributed Data Parallel (DDP) with a per-device batch size of $1$, optimized via AdamW at a learning rate of $2{\times}10^{-5}$ and gradient norm clipping of $1.0$.
The checkpoint achieving the lowest validation negative log-likelihood (NLL) is selected for evaluation.

\subsection{Continue-SFT}
Continue-SFT models left-to-right audio completion starting from a random truncation point.
For an audio codec sequence $x$ of total length $T$, a split index $s_0$ is drawn uniformly at random from $\{50,\ldots,T-100\}$, guaranteeing at least $2\,\mathrm{s}$ of prefix context and $4\,\mathrm{s}$ of target continuation.
The input format matches that of B0 pretraining, but the cross-entropy loss mask is active only for sequence indices $x_{s_0:T}$ and $\langle\mathrm{EOS}\rangle$.
A new truncation point $s_0$ is dynamically re-sampled for each track at every epoch.
Training runs for $5$ epochs ($18{,}375$ optimization steps), yielding a final validation NLL of $3.80$.

At test time, the model is conditioned on the prefix generated by frozen B0 up to the cut location $s_0$ identified in MusPR-RewriteEval, and proceeds to generate through the remainder of the original duration; the pre-existing suffix is \emph{not} concatenated back.
$K{=}4$ candidate completions are sampled at temperature $0.8$ with lyric CFG $1.3$, ranked according to the terminal win rate $w_T$ provided by the pooled Stage-II lastmos MusicGo evaluator.

\subsection{Cloze-SFT}
Cloze-SFT is designed as an auxiliary Fill-In-the-Middle (FIM) infilling model.
During training, up to eight local spans (holes) are randomly sampled per track. The length of each hole is drawn uniformly from $\{25,\ldots,100\}$ tokens ($\approx 1$--$4\,\mathrm{s}$), constrained by a $50$-token margin at both sequence boundaries and a minimum $25$-token separation between adjacent holes.
Representing the sequence as $x = \mathrm{prefix} \mathbin{\Vert} \mathrm{middle} \mathbin{\Vert} \mathrm{suffix}$, the causal autoregressive ordering is structured as:
\begin{equation}
    \bigl(
        c,\,
        \langle\mathrm{BOS}\rangle,\,
        \mathrm{prefix},\,
        \langle\mathrm{FIM\text{-}S}\rangle,\,
        \mathrm{suffix},\,
        \langle\mathrm{FIM\text{-}M}\rangle,\,
        \mathrm{middle},\,
        \langle\mathrm{EOS}\rangle
    \bigr).
\end{equation}
Cross-entropy loss is computed exclusively on the \texttt{middle} target tokens.
Since eight holes are packaged within each sequence, one training epoch effectively yields eight times as many optimization updates as Continue-SFT; model training is conducted for $3$ epochs ($88{,}200$ total steps), achieving a validation NLL of $4.42$.

During evaluation, a single hole spanning $25$--$100$ tokens is introduced at the center of the MusPR-RewriteEval target window.
Both the prefix and suffix retain the original audio tokens generated by B0.
The lyric CFG scale is set to $1.0$ (guidance is omitted as the lyric context is implicitly constrained by the observed suffix).
$K{=}4$ infill candidates are generated and ranked by their join win rate $w_{t_1}$, defined as the MusicGo score evaluated at the immediate boundary token following the restored hole.
Note that join win rate is uniquely applicable to the cloze formulation where the trailing suffix remains fixed.
At a decoding temperature of $0.8$, the exact token-level match rate between the newly generated middle segment and the ground-truth original span is effectively $0$.

\section{MusicGo and PassGRPO Training Details}~\label{app:training_details}
\subsection{Stage~I Hyperparamters}
\label{sec:appendix_hyperparams}
The default hyperparameter configurations used in Stage I training are summarized in Table~\ref{tab:stage1_hyperparams}.

\begin{table}[h]
\centering
\caption{Hyperparameter settings for Stage I supervision.}
\label{tab:stage1_hyperparams}
\begin{tabular}{llr}
\toprule
Category & Hyperparameter & Value \\
\midrule
Segment & Frame step size $g$ & $25$ ($1\,\mathrm{s}$) \\
\midrule
Loss Weights & Alignment weight $\lambda_{\mathrm{align}}$ & $7.0$ \\
 & Soft ceiling weight $\lambda_{\mathrm{soft}}$ & $0.55$ \\
 & Pairwise weight $\lambda_{\mathrm{pair}}$ & $4.0$ \\
 & Classification weight $\lambda_{\mathrm{CE}}$ & $0.15$ \\
 & Shape regularization weight $\lambda_{\mathrm{shape}}$ & $3.2$ \\
 & TD residual weight $\lambda_{\mathrm{TD}}$ & $0.05$ \\
 & Value head weight $\lambda_{\mathrm{sv}}$ & $0.3$ \\
\midrule
Loss Parameters & Margin $m$ ($\mathcal{L}_{\mathrm{pair}}$) & $0.12$ \\
 & Ceiling drop rate $\alpha$ ($\mathcal{L}_{\mathrm{soft}}$) & $0.22$ \\
 & Numerical stability $\epsilon$ & $10^{-8}$ \\
 & Discount factor $\gamma$ ($\mathcal{L}_{\mathrm{TD}}$) & $0.95$ \\
 & Oscillation threshold $\delta$ ($\mathcal{L}_{\mathrm{shape}}$) & $0.02$ \\
\bottomrule
\end{tabular}
\end{table}

\subsection{Stage~II Fine-grained Data Construction}
\label{sec:app-stage2-data}

Stage~II collects timestamped human process labels on full songs via a browser interface, converting them into continuous envelopes ($s, h$) and terminal targets ($V_T$) to train MusicGo.

\subsubsection{Interface and session flow}
Annotators complete a 5-step pipeline: (i)~latency calibration, (ii)~instructions with audio examples, (iii)~a practice track (discarded), (iv)~a background questionnaire, and (v)~formal annotation in 50-song batches. The multilingual desktop/touch UI displays lyrics and style tags throughout listening. Users trigger \texttt{H} for highlights, \texttt{F} for degradations, and Space for latency probes.

\paragraph{Latency calibration.}
Listeners undergo a synthetic probe test followed by two songs with embedded probes to establish their median reaction offset ($\mathrm{latency\_offset\_sec}$). Raw logs store unshifted player time, while cluster and token-aligned envelopes use latency-corrected times $t - \mathrm{latency\_offset\_sec}$.

\subsubsection{Highlights, degradations, and clustering}
Listeners mark salient musical moments without being required to annotate every bar:
\begin{itemize}
    \item \textbf{Highlight (\texttt{H}):} Auditorily pleasing or memorable passages (e.g., catchy hooks, strong vocals).
    \item \textbf{Degradation (\texttt{F}):} Technical flaws or unnatural audio artifacts (e.g., vocal distortion, drum drift, clipping, pitch instability). Stylistic distortions are explicitly excluded.
\end{itemize}
Repeated keypresses encode intensity, while unmarked regions remain unannotated. Same-polarity events are clustered using a $3\,\mathrm{s}$ gap threshold and assigned at least one aspect tag (Tables~\ref{tab:app-s2-h-tags} and~\ref{tab:app-s2-f-tags}).

\begin{table*}[htbp]
  \centering
  \footnotesize
  \begin{minipage}[t]{0.34\textwidth}
    \centering
    \caption{Highlight cluster tags.}
    \label{tab:app-s2-h-tags}
    \setlength{\tabcolsep}{3pt}
    \begin{tabular}{@{}l p{0.5\linewidth}@{}}
      \toprule
      Id & Meaning \\
      \midrule
      \texttt{melody\_hook} & Catchy / memorable melody \\
      \texttt{harmony\_rich} & Strong harmony \\
      \texttt{rhythm\_groove} & Groove / rhythm \\
      \texttt{vocal\_expressive} & Nuanced or skilled vocal \\
      \texttt{timbre\_contrast} & Instrument timbre that clicks \\
      \texttt{arrangement\_clever} & Clever arrangement / layers \\
      \texttt{emotion\_touching} & Emotionally spot-on \\
      \texttt{lyrics\_strong} & Strong lyrics \\
      \texttt{other\_highlight} & Other (use sparingly) \\
      \bottomrule
    \end{tabular}
  \end{minipage}
  \hfill
  \begin{minipage}[t]{0.58\textwidth}
    \centering
    \caption{Degradation cluster tags.}
    \label{tab:app-s2-f-tags}
    \setlength{\tabcolsep}{3pt}
    \begin{tabular}{@{}l p{0.4\linewidth}@{}}
      \toprule
      Id & Meaning \\
      \midrule
      \texttt{vocal\_artifact} & Distorted, muddy, cracked, or synthetic vocal \\
      \texttt{timing\_drift} & Drum drift / dropped beat / groove collapse \\
      \texttt{clip\_mud} & Harsh, clipped, or muddy instruments \\
      \texttt{timbre\_inconsistent} & Unintended vocal-timbre jump \\
      \texttt{pitch\_unstable} & Pitch off or drifting \\
      \texttt{rhythm\_unstable} & Unstable rhythm \\
      \texttt{arrangement\_abrupt} & Abrupt arrangement cut \\
      \texttt{mix\_distortion} & Mix distortion / poor audio quality \\
      \texttt{other\_degrade} & Other (use sparingly) \\
      \bottomrule
    \end{tabular}
  \end{minipage}
\end{table*}

\subsubsection{Track-level ratings and validity}
Post-listening, annotators move two independent bipolar sliders in $[-1, 1]$ accompanied by mandatory song-level reason tags:
\begin{itemize}
    \item \textbf{Personal preference ($q^{\mathrm{pref}}$):} Measures general like/dislike.
    \item \textbf{Work quality ($q$):} Measures production integrity versus degradation; scaled directly to $V_T$.
\end{itemize}

\textbf{Validity \& Token Painting:} Records are valid if both sliders/tags are complete, all clusters are tagged, and audio coverage reaches $\ge 80\%$. The finalized pool yields $1{,}274$ complete annotations ($1{,}281$ unique tracks) from 16 listeners (mean coverage $\approx 90\%$). Corrected cluster times are painted onto the $25\,\mathrm{Hz}$ codec sequence using a Gaussian kernel ($\sigma = 0.4\,\mathrm{s}$) to form $s_t$ and $h_t$. A per-annotator holdout split ($n = 60$, seed 42) is reserved for RM-S2 evaluation.

\subsection{PassGRPO Algorithm Explanation}

\begin{algorithm}[htb]
\caption{PassGRPO Algorithm}
\label{alg:passgrpo}
\begin{algorithmic}[1]
\Require Prompt $c$; Policy $\pi_\theta$; MusicGo $r_{\phi_{\mathrm{II}}^\star}$; Passage length $L$; Group size $G$
\State $p \leftarrow c$ \Comment{Initialize prefix with text prompt and audio BOS}
\While{$p$ has not terminated}
  \State Sample completions $u^{(1)},\ldots,u^{(G)} \sim \pi_\theta(\cdot \mid p)$ of length $L$
  \State Evaluate token win rates $\{w_t\}$ on $x^{(i)} = p \Vert u^{(i)}$ via $r_{\phi_{\mathrm{II}}^\star}$
  \State Calculate passage score $R_i$ via Eq.~\eqref{eq:pass-inner-R}
  \State Form passage advantage $\hat{A}_{i,t} \leftarrow \frac{1}{2}\tilde{R}_i + \frac{1}{2}\tilde{\delta}^{(i)}_{t}$ on $\mathcal{U}_i$ using fine grid $g=25$
  \State Update policy $\theta \leftarrow \theta + \eta\nabla_\theta\mathcal{J}_{\mathrm{GRPO}}(\theta)$ restricted to $\mathcal{U}_i$ ($\beta_{\mathrm{in}}=0.08$)
  \State Sample continuation index $i^{\star} \sim \pi_{\mathrm{cont}}$ via Eq.~\eqref{eq:cont-softmax}
  \State Append chosen continuation: $p \leftarrow p \Vert u^{(i^{\star})}$
\EndWhile
\State Reuse final sequence group $\{p \Vert u^{(i)}\}$ for global alignment
\State Compute track score $R^{\mathrm{song}}_i$ via Eq.~\eqref{eq:pass-song-R}
\State Form global advantage $\hat{A}_{i,t}$ across all audio tokens using coarse grid $g=L$
\State Update policy $\theta \leftarrow \theta + \eta\nabla_\theta\mathcal{J}_{\mathrm{GRPO}}(\theta)$ ($\beta=0.02$)
\end{algorithmic}
\end{algorithm}

\section{Objective Evaluation Metrics}

\begin{table}[H]
\setlength{\belowcaptionskip}{4pt}
\centering
\caption{Objective Metrics}
\label{tab:objective_metrics}
\begin{tabular}{@{}p{0.28\linewidth} p{0.62\linewidth}@{}}
  \toprule
  \textbf{Metric} & \textbf{Definition} \\
  \midrule
  Last-WR accuracy
    & Fraction of RM-S2 tracks where $w_T\ge 1/2$ iff the annotator
      marked the track intact. \\
  MOS Pearson/Spearman/MAE
    & Agreement between the model last win-rate output and the annotator's global MOS (mapped from the $[-1,1]$ slider). \\
  Q-tag P/R/F1
    & Multi-label match of predicted song-level quality-reason tags to the annotator's multi-hot, at a fixed probability threshold. \\
  SongEval (SE)
    & Average score of five-dim outputs on the waveform. \\
  Join WR $w_{\mathrm{join}}=w_{t_1}$
    & Causal MusicGo win rate at the first token after the rewritten span. \\
  Last WR $w_T$
    & Terminal win rate of the candidate selected by $w_{\mathrm{join}}$ ($K{=}4$). \\
  Win$_{\mathrm{join}}$
    & Fraction of tracks with $w_{\mathrm{join}}(m)>w_{\mathrm{join}}(\mathrm{original})$. \\
  \bottomrule
\end{tabular}
\end{table}

\end{document}